\documentclass[utf8]{FrontiersinHarvard}
\usepackage{url,hyperref,lineno,microtype,subcaption}
\usepackage[onehalfspacing]{setspace}
\usepackage{soul}
\usepackage{isomath}

\def\keyFont{\fontsize{8}{11}\helveticabold }
\def\firstAuthorLast{Vigeesh {et~al.}}
\def\Authors{G. Vigeesh\,$^{1,*}$, F. Riva\,$^{2}$ and O. Steiner\,$^{1,2}$}

\def\Address{$^{1}$ Institut f\"{u}r Sonnenphysik (KIS), Georges-K\"ohler-Allee 401A, 79110 Freiburg, Germany\\
$^{2}$ Istituto richerce solari Aldo e Cele Dacc\'{o} (IRSOL), Faculty of Informatics, Universit\`a della Svizzera italiana (USI), 6605 Locarno, Switzerland}

\def\corrAuthor{Corresponding Author}
\def\corrEmail{vigeesh@leibniz-kis.de}

\begin{document}
\onecolumn
\firstpage{1}

\title[Magnetic loop emergence at sub-granular scale]{Emergence of a sub-granular magnetic loop near the edge of a granule} 

\author[\firstAuthorLast ]{\Authors} 
\address{} 
\correspondance{} 

\extraAuth{}

\maketitle

\begin{abstract}

\section{}
The quiet Sun magnetic fields have been suggested to be due to magnetic flux  emergence at granular and sub-granular scales. The magnetohydrodynamic processes responsible for this small-scale flux emergence are not fully understood.
In this work, we look at a single event of sub-granular flux emergence in a high-resolution radiative magnetohydrodynamic simulation carried out using the CO5BOLD code with a grid spacing of 5\,km. The study focuses on a small region where a newly formed intergranular lane hosts a horizontal magnetic flux bundle. The fate of this flux tube is dictated by the flow field at the edge of the fragmented granule. We follow the sequence of events in greater detail to understand the interaction between the plasma flow and the magnetic field. We identify a mechanism, confined to a very shallow layer, by which the plasma flow drives the magnetic flux tube to reemerge as a tiny magnetic loop within a timespan of 6~minutes. These results show how near surface horizontal vortex flows at the periphery of granules can recycle small-scale magnetic fields.
\tiny
 \keyFont{ \section{Keywords:} Sun: photosphere, Sun: granulation, Sun: magnetic fields, magnetohydrodynamics (MHD), numerical simulations, Quiet sun}
\end{abstract}

\section{Introduction}\label{s:introduction}
Magnetograms of the quiet solar photosphere show mixed-polarity magnetic fields organized into weak internetwork fields within the interiors of supergranular cells and a network of strong fields outlining the cell boundaries \citep{2009SSRv..144..275D,2019LRSP...16....1B}. 
While the quiet Sun network is mainly formed by vertical magnetic field concentrations surpassing kiloGauss (kG) flux density at the photospheric level, the internetwork areas show a predominance of horizontal magnetic fields \citep{1996ApJ...460.1019L, 2008ApJ...672.1237L}. These transient horizontal fields in the internetwork are a result of the granular-scale magnetoconvective processes that occur in the near-surface layers of the Sun. They provide a constant supply of magnetic flux part of which eventually ends up in the quiet Sun network \citep{2014ApJ...797...49G,2016ApJ...820...35G,2017ApJS..229...17S}. 
Studying how the granular magnetoconvection operates and how magnetic flux emerges in the internetwork is therefore key to understanding quiet Sun magnetism.

Small-scale magnetic flux emergence has been studied with spectropolarimetric data from space (\textit{Hinode}/SOT), balloon-borne flights (Sunrise/IMaX), and from ground-based solar telescopes, as well as with the help of numerical simulations.
Early observations showed how granular flows are responsible for creating transient horizontal fields \citep{2002ApJ...569..474D}, with later studies revealing a variety of  properties related to both the line-of-sight and the transverse magnetic field components during emergence near disk center. Magnetic flux on granular scales can appear as patches with single polarity of the line-of-sight component (unipolar patches), or as connected bipolar structures, or more complex mixed-polarity clusters. Although observations show that unipolar emergences are common, the physical mechanisms responsible for them remain unclear, and proposed explanations include the coalescence of pre-existing, unresolved flux, and bipolar emergence whose opposite-polarity footpoints falls below detection limit \citep{2008ApJ...674..520L,2008A&A...481L..33O}. The occurrence of horizontal fields is mainly associated with pairs or clusters of multipolar magnetic features. The appearance of magnetic fields in the form of sheets that emerge in the photosphere and expand horizontally with the granular flow covering the entire granule or part of it provides weak horizontal fields \citep{2008ApJ...680L..85S, 2019A&A...622L..12F,2025A&A...695A..45D}.
Tiny magnetic loops that emerge within granules initially show up as horizontal fields that later evolve to opposite polarity vertical field patches \citep{2007ApJ...666L.137C,2009ApJ...700.1391M, 2010ApJ...713.1310I,2010A&A...511A..14G, 2012ApJ...745..160G, 2022ApJ...925..188G,2023ApJ...944..150C, 2023ApJ...955L..36C}. For an extensive review on observational aspects of the flux emergence, we refer to \cite{2019LRSP...16....1B}.

Numerical simulations have provided further insight into the magnetohydrodynamic processes driving these flux-emergence events. Small-scale magnetic structures in the form of loops or sheets naturally occur in realistic simulations of solar magnetoconvection \citep{2006ApJ...642.1246S, 2008A&A...481L...5S,2010A&A...513A...1D,2015ApJ...809...84K, 2019ApJ...878...40M, 2025ApJ...990..195G}. In particular, numerical experiments have been performed, where specifically prescribed initial conditions are introduced into a previously established realistic model. Studies of flux emergence by \citet{2007A&A...467..703C} show how an initially horizontal flux tube placed below the surface rises and emerges above granules, creating transient horizontal fields. Depending on the field strength and twist of the initial flux tube, the granular flow may get modified during the tube's rise. Such twisted flux tubes are thought to originate from the retraction of horizontal fields, which form a U-loop below a newly formed intergranular lane \citep{2009A&A...507..949T}.
\citet{2018ApJ...859L..26M} found that loop-like structures can emerge from depths of up to 1~Mm below the surface. Horizontal vortex tubes that naturally form along the edges of granules \citep{2010ApJ...723L.180S} can interact with small-scale magnetic fields \citep{2020ApJ...903L..10F}, revealing how magnetic fields are brought to the surface by the vortex flow and re-emerge within granules. These processes form part of the shallow recirculation that help in maintaining the quiet Sun magnetic field \citep{2018ApJ...859..161R, 2023SSRv..219...36R}.

The spatial resolution and temporal cadence offered by the National Science Foundation’s 4 m aperture Daniel K. Inouye Solar Telescope \citep[DKIST;][]{2020SoPh..295..172R} allows for a more detailed study of such flux emergence processes \citep{2021SoPh..296...70R}. The slit-based Visible Spectro-Polarimeter \citep[ViSP;][]{2022SoPh..297...22D} and the dual Fabry–P\'{e}rot imaging spectropolarimeter, Visible Tunable Filter \citep[VTF;][]{2014SPIE.9147E..0ES,2025NatAs...9.1098K} complement each other in providing high-polarimetric sensitivity and spectral resolution as well as two-dimensional coverage and sufficiently high cadence, needed to follow the fast dynamics of small-scale flux emergence events. Current radiative-magnetohydrodynamic (RMHD) numerical models of the near-surface convection can resolve scales below DKIST's 20~km spatial resolution (at 520~nm). A detailed study of the emergence processes in these numerical experiments can provide useful insights for interpreting DKIST observations that are specifically aimed at studying sub-granular magnetic flux emergence.  

In this work, we analyze an event of a small-scale magnetic flux emergence in a high-resolution CO5BOLD \citep{2012JCoPh.231..919F} simulation. A horizontal flux tube present below the surface in a newly formed intergranular lane is advected by the vortex flow at the edge of the fragmented granule. The magnetic flux tube eventually emerges above the surface as a tiny magnetic loop with its footpoints anchored in the intergranular lane. We follow the dynamics of this magnetic flux tube and determine how the vortex flow affects the tube and what drives its rise above the surface. 

The paper is structured as follows: in Section~\ref{s:mat_methods} we describe the simulation, the emergence event, and the analysis methods. Section~\ref{s:results} presents the results of the analysis and the discussion and conclusion are presented in Section~\ref{s:discussion}.   

\section{Materials and Methods}\label{s:mat_methods}
\subsection{CO5BOLD simulations}\label{ss:co5bold}
The simulations were carried out using the CO5BOLD code \citep{2012JCoPh.231..919F}, which solves the time-dependent ideal MHD equations in conservation law form. These equations describe, respectively, the conservation of mass, momentum (with gravity as a source term), magnetic flux, and total energy (including the effects of radiative energy transfer), and are given as,

\begin{equation}
	\frac{\partial \rho}{\partial t} + \nabla \cdot (\rho \mathbf{v}) = 0,
	\label{eq:continuity}
\end{equation}
\begin{equation}
	\frac{\partial \rho \mathbf{v}}{\partial t} + \nabla \cdot \tensorsym{T} = \rho \mathbf{g},
	\label{eq:momentum}
\end{equation}
\begin{equation}
    \frac{\partial \mathbf{B}}{\partial t} + \nabla \cdot ( \mathbf{v} \mathbf{B} -  \mathbf{B} \mathbf{v}) = 0,
    \label{eq:induction}
\end{equation}
\begin{equation}
	\frac{\partial \rho e_{\text{tot}}}{\partial t} + \nabla \cdot \mathbf{F}_{\text{tot}} = 0,
	\label{eq:energy}
\end{equation}
where $\rho$ is the mass density, $\mathbf{v}$ the velocity, $\mathbf{B}$ the magnetic field (normalized by $\sqrt{4\pi}$), $e_{\text{tot}}$ the total energy and $\mathbf{F}_{\text{tot}}$ the total energy flux, which also includes contributions from the radiative energy flux $\mathbf{F}_{\text{rad}}$ as described in \citet{2012JCoPh.231..919F}. The total stress tensor is given as
\begin{equation}
	\tensorsym{T} = \rho \mathbf{v}\mathbf{v} + \left(p + \frac{\mathbf{B}\cdot\mathbf{B}}{2}\right)\tensorsym{I} - \mathbf{B}\mathbf{B}
	\label{eq:stresstensor}
\end{equation}
with $p$ the gas pressure and $\tensorsym{I}$ represents the identity matrix. The acceleration due to gravity is constant, $\mathbf{g} = - g \mathbf{\hat{z}}$ with the gravitational acceleration at the solar surface $g = 275~\mathrm{m\,s^{-2}}$. The Eqs.~(\ref{eq:continuity})-(\ref{eq:energy})  are solved on a Cartesian grid based on a conservative finite-volume scheme using an approximate Riemann solver. We used a general equation of state for the solar plasma with the chemical elemental abundances taken from the CIFIST project \citep{2009MmSAI..80..711L}. Radiative transfer is computed with long-characteristics and a multi-group scheme using tabulated MARCS opacities \citep{2008A&A...486..951G} with 12 opacity bins. We use the latest version of the CO5BOLD code, with its hybrid MPI (Message Passing Interface)/OpenMP parallelization capabilities \citep{2022A&A...660A.115R,2024A&A...684A...7R}.

The model used in this study is based on a relaxed solar convection model computed using CO5BOLD \citep{2018Calvo_thesis}, interpolated to twice its original resolution. This new high-resolution model was recently used in \cite{2026A&A...714A...9B} to study a granular collapse event that demonstrated excellent agreement with the observations.
The computational domain spans $9.6\times9.6\times2.56$ Mm$^3$ in the two horizontal and one vertical directions, discretized in $1920\times1920\times512$ grid cells of equal size and edge lengths. The vertical extent of the box covers from $z=-1.24$~Mm below to 1.32~Mm above the mean Rosseland optical depth $\tau_{\text R} = 1$ surface. 

The top boundary is open for both fluid flow and outward radiation, with an exponentially decreasing mass density for the boundary cells outside the physical domain. The vertical component of the magnetic field is constant across the boundary, and the transverse component of the field drops to zero at the boundary, thus forcing the magnetic field to be vertical at the top. The bottom boundary conditions for the magnetic field are the same as for the top boundary. The bottom boundary is open for fluid flow, and the inflowing material into the box from below carries a constant specific entropy of $1.775 \times 10^9~{\rm erg~g^{-1}~K^{-1}}$, which results in a radiative flux at the top of the box corresponding to the effective temperature of $T_{\rm eff} \approx 5770$~K of the Sun. The boundary conditions in the lateral directions are periodic. A homogeneous vertical field of 50 G magnetic flux density was added to the model at time $t=5646$~s. We then let the model evolve for several convective turnover time scales ($\tau_{\rm{turnover}}\approx150$~s, given a pressure scale height of 150~km and a characteristic vertical velocity of 1 km/s near the surface layers) and relax until the radiative flux at the top boundary as well as the computational time steps have stabilized in the sense that they fluctuate around constant values. After $t=8193$~s, the full 3D state is saved at a cadence of 30~s, while the emergent bolometric intensity is captured at 1~s cadence over the entire time range. Additionally, the full 3D state of a smaller region of interest is saved at a cadence of 1 s as detailed in the following subsection. 
The top boundary condition on the magnetic field influences mainly the region above a mean height of $z=765$~km, where the average plasma $\beta$ (the ratio of gas to magnetic pressure) is below unity and where the model evolves to a state in which the magnetic field is predominantly vertical.
Below this layer (average $\beta>1$), granular convection dominates the plasma dynamics and produces horizontal magnetic fields throughout the near-surface layers, independently of the initial magnetic configuration. Another consequence of this boundary condition is that the Poynting flux at the top boundary vanishes so that magnetic waves that carry Poynting flux are reflected.
An initial field configuration of 50 G was used to model a typical quiet Sun internetwork region. 
There is additional unsigned magnetic flux produced by bending and tangling of the initially uniform vertical magnetic field by convective motions and presumably by action of the small-scale dynamo so that the absolute mean magnetic field strength at the surface is around 135~G.

\subsection{Analysis of the selected region of interest}\label{ss:analysis}

\begin{figure}[h!]
	\centering
	\includegraphics[width=0.5\textwidth]{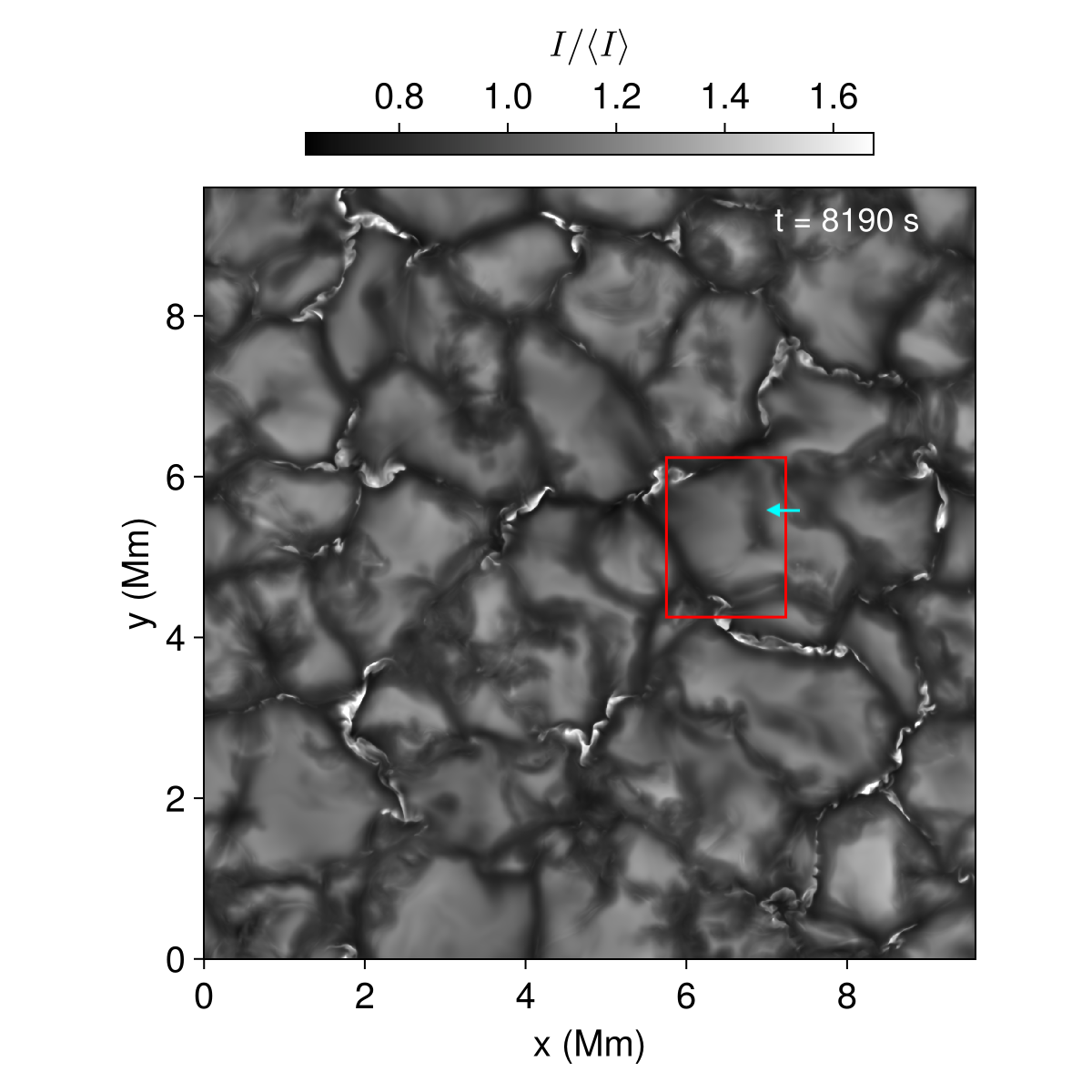}
	\caption{Emergent bolometric intensity over the full field of view from the CO5BOLD simulation at $t=8190$~s. The region of interest is marked with a red box. The cyan arrow points to the newly formed dark intergranular lane.}
	\label{fig:full_fov}
\end{figure}

Figure~\ref{fig:full_fov} shows the emergent bolometric intensity from the box over the full field of view (FOV) at time $t=8190$~s, showing the granular structure of magneto-convection. We focus on a small region, marked with a red box that extends from 5.75~Mm to 7.24~Mm in the $x$ direction and from 4.25~Mm to 6.24~Mm in the $y$ direction, where a large granule fragments, forming a new dark intergranular lane (indicated by the cyan arrow). To follow the event in greater detail, the full 3D data from this region spanning from $z=-740$ to $760$~km is stored at a cadence of 1~s from $t=8343$~s to $8553$~s.
In this selected region, we follow the development of a vortex flow whose axis lies in the horizontal plane and is aligned along the $y$-coordinate direction, together with the evolution of a magnetic flux tube trapped within it. Both the vortex axis and the flux tube lie parallel to the newly formed intergranular lane along the $y$-coordinate direction. For this analysis, we therefore focus mainly on the vertical $x$-$z$ cross-section at $y=5.6525$~Mm, which cuts the tube and vortex nearly perpendicular to their axes. Prior to the analysis of the two-dimensional slice but after the simulation run, all derivatives of Eqs.~(\ref{eq:force_budget})-(\ref{eq:vorticity}) are evaluated from the derivatives of the primitive variables internal energy ($e$), density ($\rho$), velocity ($\mathbf{v}$), and magnetic field ($\mathbf{B}$) in the natively three-dimensional space.
From the momentum equation (Eqs.~\ref{eq:momentum} \& \ref{eq:stresstensor}), we analyze the vertical force balance acting on the flux tube by considering the $z$-component of the momentum equation,
\begin{equation}
	\frac{\partial (\rho v_z)}{\partial t} =
    - \left[\nabla\cdot(\rho\mathbf{v}\mathbf{v})\right]_z
    -\,\frac{\partial p}{\partial z}-\rho g
	+\left[\nabla\cdot\mathbf{B}\mathbf{B}\right]_z-\frac{\partial}{\partial z}\frac{B^2}{2},
	\label{eq:force_budget}
\end{equation}
where the first term in the right hand side is the divergence of the momentum flux, the second and third terms are the pressure-gradient and gravitational forces, and the fourth and fifth terms are the magnetic tension and the magnetic-pressure gradient, which together constitute the vertical Lorentz force (${F_{L,z}}$). The momentum flux divergence term can be further decomposed as, 
\begin{equation}
    - \nabla\cdot(\rho\mathbf{v}\mathbf{v}) = -  \mathbf{v}\,\nabla\cdot(\rho\mathbf{v})  - \rho \nabla\tfrac{v^2}{2} + \rho (\mathbf{v}\times\boldsymbol{\omega}),
    \label{eq:advection_decomp}
\end{equation}
to reveal the contribution from the vorticity, $\boldsymbol{\omega}=\nabla\times\mathbf{v}$. 

The flux tube is followed in the selected $x$-$z$ plane by applying a mask. We define the flux tube mask as a connected region around the peak of $|B_y|$ in which $|B_y|>0.5(|B_y|_{\rm median} + |B_y|_{\rm max})$ in the selected plane. The centroid of the mask defines the position of the axis of the tube in this plane. The averages are taken over the mask. 
We also define a mask for the conditions in the surroundings of the magnetic flux bundle. It encompasses a layer extending in the $x$ direction at the same height and of the same thickness, but excluding the flux-tube mask. Horizontally, this mask covers a range from $x=6.5325$ to $6.7625$~Mm as the flux tube stays always within this bound during the entire time span.
The reference stratification of pressure ($p_{\rm ref}$) and density ($\rho_{\rm ref}$) is computed by horizontal averages from $x=6.5325$ to $6.7625$~Mm as a function of height, excluding the flux-tube mask and a 25~km wide band surrounding it.
The buoyancy force acting on the tube is then estimated as $F_{\rm buoy} = - (\rho - \rho_{\rm ref})g$, with $\rho$ the density averaged over the flux-tube mask.     

We also follow the evolution of the vortex flow by analysing the equation of vorticity obtained by taking the curl of the momentum equation \citep[e.g.][]{2011A&A...526A...5S,2020A&A...639A.118C},
\begin{equation}
\begin{split}
	\frac{\partial \boldsymbol{\omega}}{\partial t} + (\mathbf{v}\cdot\nabla)\boldsymbol{\omega} & =
	\underbrace{-\boldsymbol{\omega}(\nabla\cdot\mathbf{v})}_{T_0}
	+\underbrace{(\boldsymbol{\omega}\cdot\nabla)\mathbf{v}}_{T_1}
	\underbrace{-\nabla\frac{1}{\rho}\times\nabla p}_{T_2} \\
	& \underbrace{-\nabla\frac{1}{\rho}\times\left[\nabla\frac{B^2}{2}-(\mathbf{B}\cdot\nabla)\mathbf{B}\right]}_{T_3}
	+\underbrace{\frac{1}{\rho}\nabla\times\left[(\mathbf{B}\cdot\nabla)\mathbf{B}\right]}_{T_4},
\end{split}
	\label{eq:vorticity}
\end{equation}
where $T_0$ describes the change of vorticity by compression or expansion, $T_1$ stretching and tilting of vortex lines, $T_2$ hydrodynamic baroclinic generation, and the $T_3$ and $T_4$ are due to the magnetic baroclinic and the magnetic tension contribution, respectively. The vortex tube is aligned along the $y$ direction, so we analyze the $y$ components $T_{i,y}$ only.

\section{Results}\label{s:results} 
\subsection{Horizontal magnetic flux bundle in a newly formed intergranular lane}\label{ss:initial_field}
\begin{figure*}[ht!]
	\begin{center}
		\includegraphics[width=1.\textwidth]{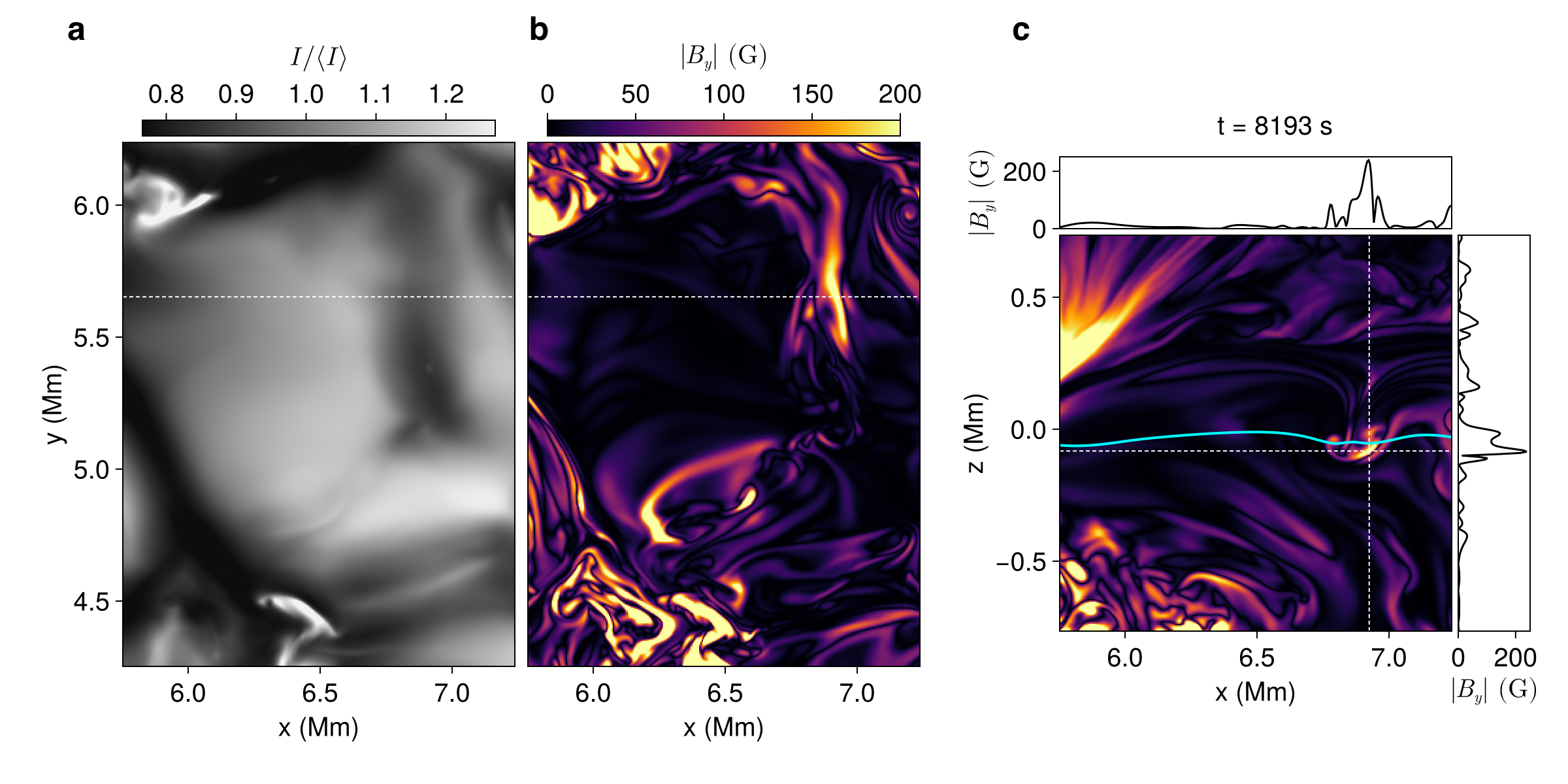}
	\end{center}
	\caption{Horizontal magnetic flux bundle in a newly formed intergranular lane at time $t=8193$~s. a)~Emergent bolometric intensity. b)~$|B_y|$ at $z=-80$\,km. c)~$|B_y|$ in the $x$-$z$ plane at $y=5.6525$~Mm, with the value of $|B_y|$ along the dashed lines in the top and right margin panels. The dashed lines pass through the peak value of $|B_y|$ of 238~G at $(x,z) = (6.925, -0.08)$~Mm. The cyan contour in c) marks the $\tau_{\text R}=1$ surface and the white dashed horizontal line in a) and b) the position of the vertical section shown in c).}
	\label{fig:horizontal_field_formation}
\end{figure*}

In the selected region of interest (see Figure~\ref{fig:full_fov}), a large granule fragments, resulting in a new intergranular lane extending along the $y$ direction at $x\approx 6.9$~Mm. Just beneath the visible surface, i.e., below the surface of Rosseland optical depth $\tau_{\text R}=1$ and within the intergranular lane, a horizontal magnetic flux bundle is seen, aligned with the lane. Although the origin of this horizontal flux bundle is not studied here, we identified several such interganular lanes that are devoid of vertical fields but host purely horizontal, lane-aligned magnetic fields. It  may be formed by overlying magnetic fields submerging into the newly forming downdrafts. The investigation into the origin and the role of magnetic fields in the formation of this newly forming interganular lane is beyond the scope of this study.
Figure~\ref{fig:horizontal_field_formation}a-b shows the bolometric intensity emerging from the selected region at $t=8193$~s and the value of $|B_y|$ on a horizontal plane at $z=-80$~km. The right panel shows $|B_y|$ on a vertical cross-section on the $x$-$z$ plane cutting the flux bundle. The plot of $|B_y|$ along the dashed lines is also shown adjacent to the panel. The field strength of the flux tube surpassess 230~G and is located slightly below the $\tau_{\text R}=1$ surface. 

\begin{figure*}[h!]
	\centering
	\includegraphics[width=1.\textwidth]{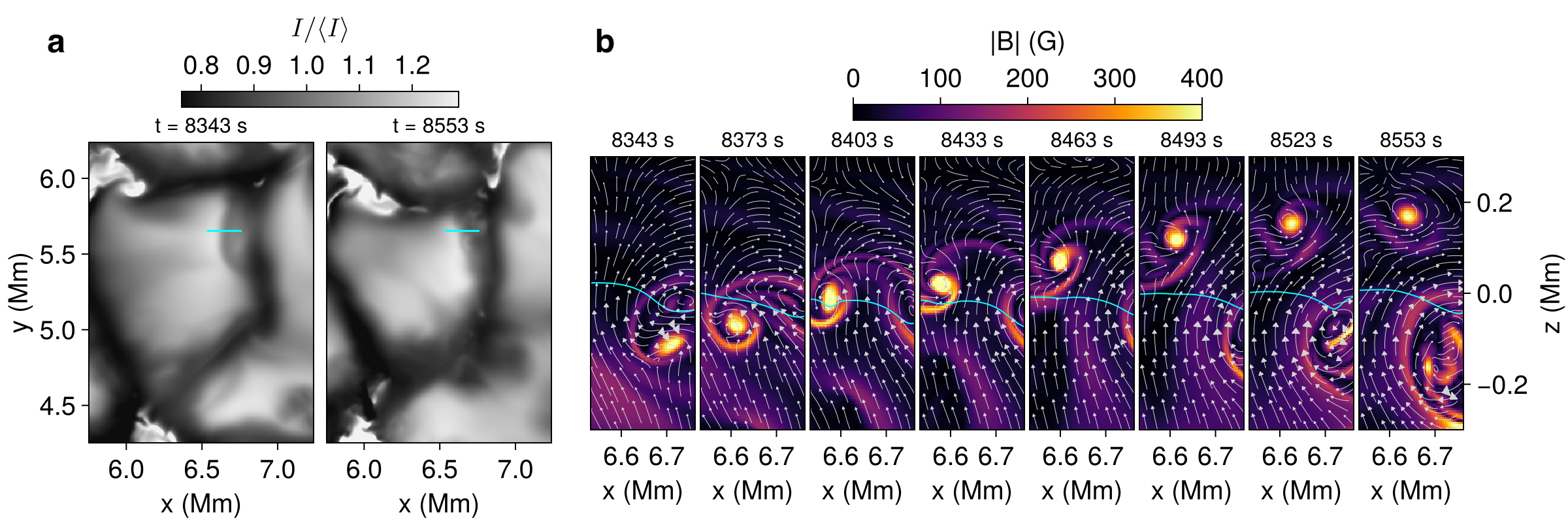}
	\caption{Emergence of the horizontal magnetic flux tube. a) Emergent bolometric intensity at $t=8343$~s and $t=8553$~s. The cyan line marks the $x$-$z$ slice at $y=5.6525$~Mm shown on the sequence of panels to the right. b) Time sequence of the magnetic field strength, $|\mathbf{B}|$ (Gauss) in the $x$-$z$ plane at $y=5.6525$~Mm. 
    The cyan curves represent the $\\tau_{\text R}=1$ surface and arrows represent the flow field in the plane.}
	\label{fig:emergence}
\end{figure*}

Next to the newly formed lane, the granule develops an elongated bright rimmed dark lane feature (at $x\approx 6.7$~Mm and from $y\approx 5.3$~Mm to $y\approx 5.9$~Mm, best seen in the first panel of Fig.~\ref{fig:emergence}), a so called granular lane, which is known to be associated with a horizontal vortex tube at the edges of a granule \citep{2010ApJ...723L.180S,2020ApJ...903L..10F}. In the course of the next 210~s, this granular lane evolves and disappears. The horizontal magnetic flux bundle seen earlier at $t=8193$~s gets advected following the rolling flow of the vortex tube at the edge of the granule. Consequently, the advected field bundle emerges as a small magnetic loop above the visible surface at the location of the granular lane around $t\approx8400$~s. Figure~\ref{fig:emergence} shows this course of action in more detail. The two panels to the left show the emergent bolometric intensity at two different times. The series of panels to the right display the time sequence of the magnetic field strength in the vertical $x$-$z$ plane of width and location as indicated by the cyan solid lines in the intensity panels to the left. Here we see how the magentic flux bundle that has at initial time $t=8343$~s a maximum field strength of around 421~G, is located 70 km  below the $\tau_{\rm R}=1$ surface, and has a FWHM along $x$ and $z$ of 33 and 48 km, respectively, evolves with time.
The cyan curves in the series of panels to the right mark the $\tau_{\text R}=1$ surface which can be seen to change with time. 

\subsection{Emergence of the horizontal magnetic flux tube}\label{ss:emergence}
\begin{figure*}[ht!]
	\centering
	\includegraphics[width=1.\linewidth]{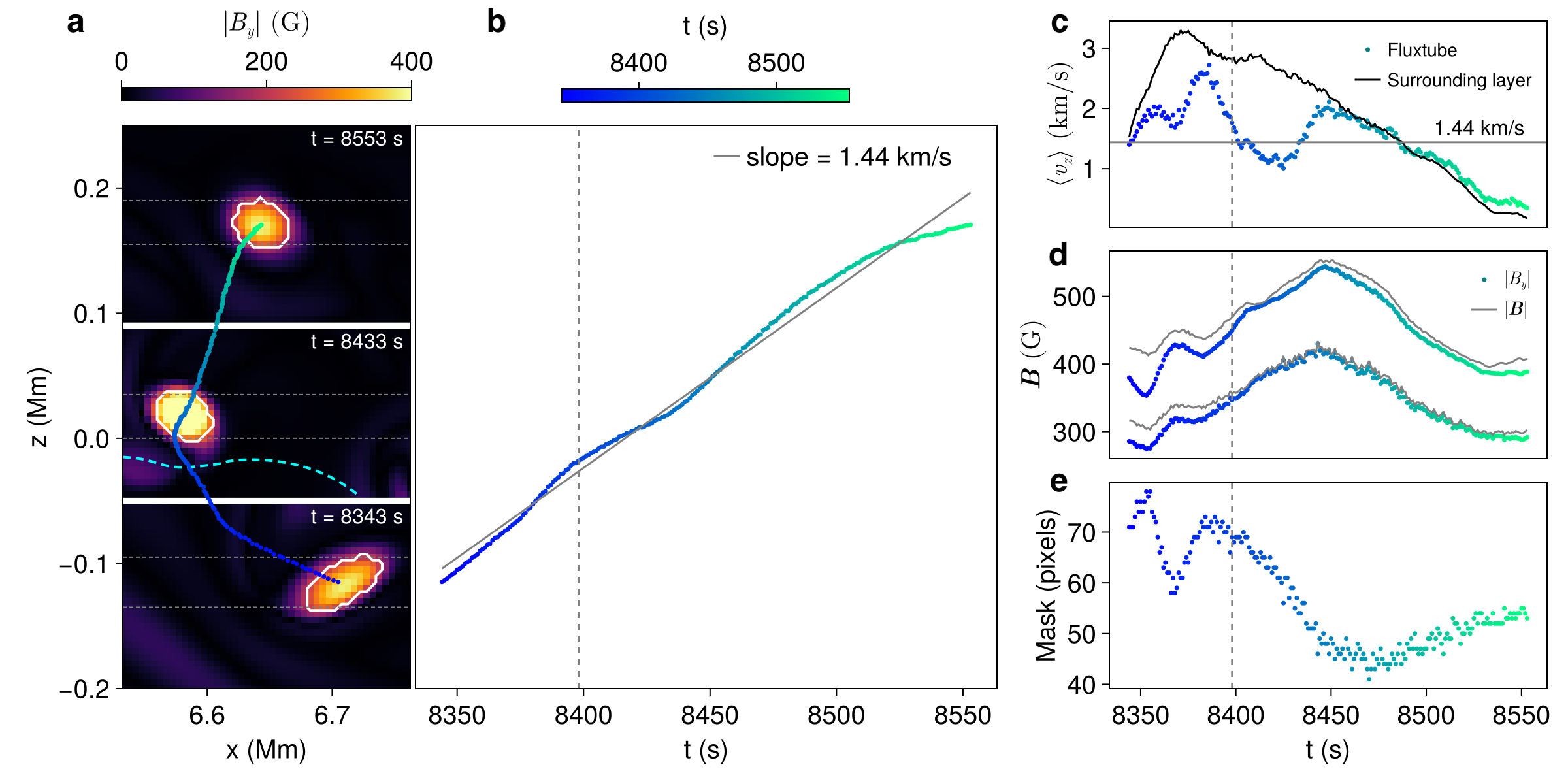}
	\caption{Trajectory of the flux bundle in the $x$-$z$ slice at $y=5.6525$~Mm. a) $|B_y|$ at $t=8344$, $8433$, and $8553$~s, each instant shown in the height range the tube occupies at the given time. The flux-tube mask is shown as the white contour and the trajectory of the centroid is shown by the dotted curve, where colors represent the progress in time. The gray dashed lines mark the vertical extents of the surrounding layer mask. The cyan dashed line represents the $\tau_{\text R}=1$ surface at $t=8433$~s. b) The $z$ location of the centroid as a function of time, with a linear fit. c) The mean $v_z$ within the mask (dots) and in the surrounding region (black curve), with the horizontal solid line marking the fitted ascent speed. d) Maximum and mean (upper and lower pair of curves, respectively) $|B_y|$ (colored dots) and $|\mathbf{B}|$ (grey curves) within the flux-tube mask. The vertical dashed line marks the time when the centroid crosses the mean $\tau_{\text R}=1$ surface.e) The number of pixels covered by the mask.}
	\label{fig:centroid_follow}
\end{figure*}

We follow the rise of the magnetic flux tube in the $x$-$z$ plane at 1\,s cadence. Starting at $t=8343$~s, we construct a mask to locate the flux tube in this plane as described in Sect.\ref{ss:analysis}. Figure~\ref{fig:centroid_follow} shows in the leftmost panel a) the value of $|B_y|$ at times $t=8343$, $8433$, and $8553$~s, each shown in the height range the tube occupies at the given time. The flux-tube mask is indicated by the white contour and the trajectory of the mask centroid is given by the colored curve traversing the plane, where the color represents the time. The surface of $\tau_{\text R}=1$ is shown as a dashed cyan curve at $t=8433$~s. The horizontal dashed lines mark the surrounding layer (see Sect.\ref{ss:analysis}) that lies outside the flux-tube mask but within its height range. The adjacent panel b) to the right shows the vertical position of the centroid as a function of time. A linear fit to this path shows that the flux bundle ascends at a speed of approximately 1.44~km/s with the flux tube decelerating above $z=160$~km. The mean vertical flow within the mask and in the surroundings as a function of time is shown in the top panel c) to the very right. There, the blue dotted curve showing the mean vertical flow within the mask approximately corresponds to the time derivative of the blue curve of panel b), which is the vertical speed of the centroid. Panel d) shows the maximum and the mean magnetic field strength and the maximum and the mean absolute value of the $B_{y}$ component of the flux tube. The total area covered by the mask changes as a function of time due to the changing threshold (see Sect.~\ref{ss:analysis}). The change in area of the mask in terms of the pixels covered is shown in the panel e). The mean vertical velocity within the tube is smaller than within the surrounding layer, suggesting that the flux tube experiences a drag due to the surrounding flow and therefore, rising more slowly than its surroundings. 

The mean field strength in the tube increases from 324~G at $t=8344$~s to 452~G at $t=8443$~s after which it decreases. The corresponding change in area covered by the mask shows that the flux bundle becomes more compact, with the maximum field strength reaching 553 G. Most of the field is directed along the $y$-direction as can be seen by comparing $|B|$ with $|B_y|$. The fact that the maximal and mean field strengths in Fig.~\ref{fig:centroid_follow}\,d run fairly parallel tells us that this rise in the mean field strength is real and not due to the choice of threshold for the mask area. Throughout the analysed time sequence we find that the flux tube is located in the same location where the vorticity $|\omega_y|$ has a local maximum, suggesting that the flux tube is trapped in the eye of the horizontally aligned vortex flow. 

\subsection{Vorticity generation and evolution}\label{ss:vorticity}
\begin{figure*}[h!]
	\begin{center}
		\includegraphics[width=1.\textwidth]{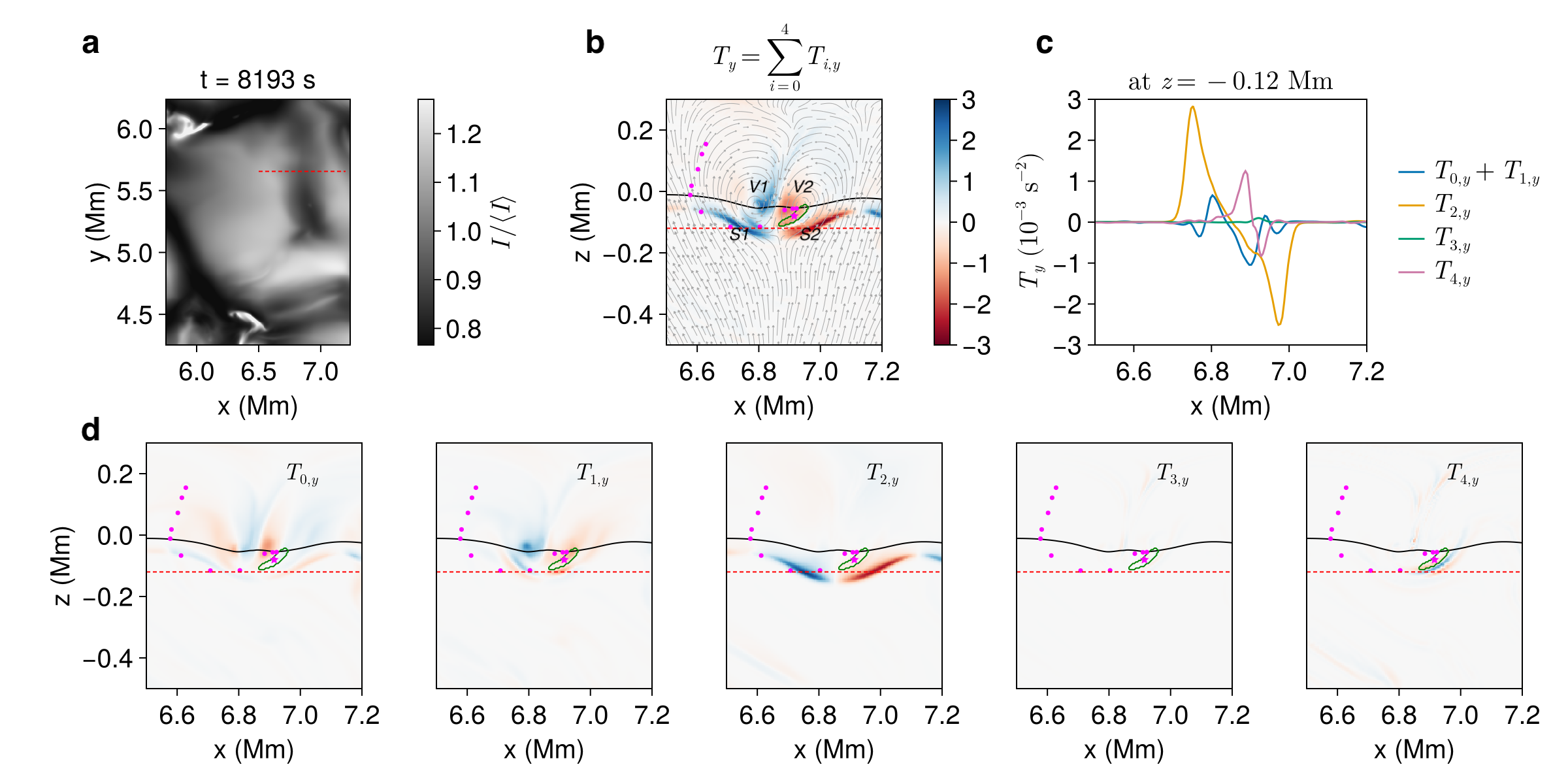}
	\end{center}
	\caption{Source terms of the $y$-component of the vorticity equation at $t=8193$~s. a) Emergent bolometric intensity, with the dashed red line marking the $x$-$z$ slice at $y=5.6525$~Mm presented in all the other panels. b) Sum of the $T_y$ terms of Eq.~\ref{eq:vorticity}. c) Individual terms along the red dashed line in panel a) at a depth of $z=-120$~km. d) The bottom panels shows the individual source terms. The black contour marks the optical depth $\tau_{\text R} =1$. The magenta dots show the location of the flux tube centroid with a 30~s interval between $t=8193$~s and $t=8523$~s. The star marks the centroid and the green contour represents the flux tube mask at $t=8193$~s. The horizontal dashed red line in panels b) and d) marks the height which panel c) refers to.}
    \label{fig:vorticity_terms_snapshot}
\end{figure*}

To first understand how the vortex originates in the newly formed intergranular lane, we look at the vorticity evolution equation given by Eq.~\ref{eq:vorticity}.
Since the vortex tube is aligned mainly along the $y$-direction, we are interested in the evolution of $\omega_y$. Figure~\ref{fig:vorticity_terms_snapshot} shows the source terms of the $\omega_y$ equation at $t=8193$~s, few seconds after the formation of the new intergranular lane. 
The bottom panels in the figure show the different terms on the selected $x$-$z$ plane that cuts the vortex tube perpendicular to its axis, while panel c displays the different terms along the $x$-axis at $z=-120$~km. Here, we see that $T_{2,y}$ forms a pair of contributions of opposite sign on either side of the newly forming lane.
We note that in panel b), although the combined effect of $T_0$ and $T_1$ are of the same magnitude as the $T_2$ term, they are only responsible for modifying the vorticity that is already present or generated by the $T_2$ term near the $\tau_{\text R}=1$ layer. This is also obvious from the vorticity equation, Eq.~(\ref{eq:vorticity}), which shows that $T_0$ and $T_1$ vanish for $\omega = 0$ while $T_2$ genuinely produces vorticity. In fact, 180~s earlier (not shown here) there is no contribution from $T_0$ or $T_1$ at all, while the production of vorticity due to $T_2$, which arises from the horizontal density difference between the edge of the granule and the cool intergranular downflow region, takes place already in the shearing regions \textit{S1} and \textit{S2} indicated in panel b). This shearing propels vortical motion with corresponding vorticity, which then becomes amplified due to the $T_0$ and $T_1$ terms in locations \textit{V1} and \textit{V2}, which are the center locations of the vortical flows visible from the streamlines indicated in panel b). We also note that $T_{2,y}$ is slightly asymmetric with the left part being a bit stronger than the right one, which leads to a stronger vortex at the granular edge compared to the vortex closer to within the granular lane.
We find that after the generation of vorticity by the baroclinic term has taken place in the early stages, the following evolution of the vorticity is dictated mainly by the combination of the compression/expansion, $T_{0,y}$ and the stretching/tilting, $T_{1,y}$ terms. This is particularly evident in the later stages when the contribution from the $T_2$ term is significantly reduced, especially in the vortex centers \textit{V1} and \textit{V2}.

\begin{figure*}[h!]
	\begin{center}
		\includegraphics[width=1\textwidth]{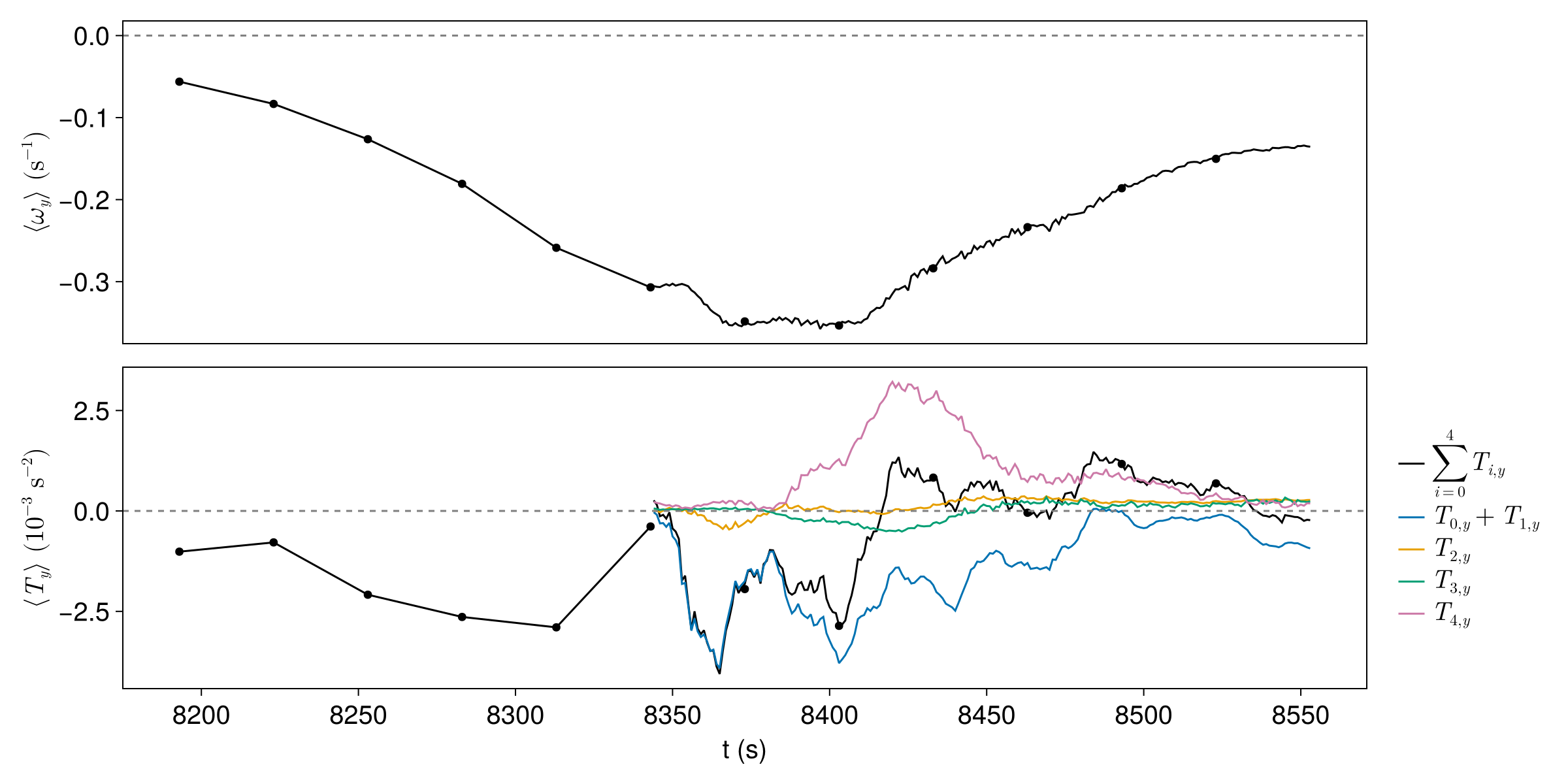}
	\end{center}
	\caption{Mean vorticity $\omega_y$ (top panel) and the mean source terms of the vorticity equation (bottom panel) within the flux-tube mask. Dots are separated at 30~s interval and the curves in the interval from $t=8344$\,s to $t=8553$\,s are shown at a cadence of 1~s.} 
    \label{fig:omega_T_as_time}
\end{figure*}

We now turn to the interaction between the vortex flows and the magnetic flux tube. Initially, the tube (the green contour representing the mask with its centroid marked with the magenta star, also refer to Fig~\ref{fig:horizontal_field_formation}c) is trapped in the eye of the counter-clockwise vortex flow (marked as \textit{V2}) within the intergranular lane (Fig.~\ref{fig:vorticity_terms_snapshot}b). In the following, this vortex, along with the embedded flux tube, gets caught in the flow at the periphery of the stronger, clockwise vortex at the edge of the adjacent granule (marked as \textit{V1}). At the time of the first panel of Fig.~\ref{fig:emergence}b) it is located (magenta star) below the vortex at the granular edge and already fully trapped in its region of influence  and is further transported to the left and upwards above the $\tau_{\text R}=1$ surface following the trajectory represented by the magenta dots.
Figure~\ref{fig:omega_T_as_time} shows the evolution of the mean $\omega_y$ and its source terms in the region occupied by the magnetic flux-tube from time $t=8344$~s to $t=8553$~s. As described in the earlier sections, the quantities are averages computed over the mask that defines the flux-tube in the $x$-$z$ plane for a given time instance. In the figure, we also show the mean $\omega_y$ and the sum of the $T_{y}$ terms starting at $t=8193$~s to $8343$~s for every 30~s interval, after which all the terms of $T_{y}$ are shown at a cadence of 1~s. The mean value of $\omega_y$ decreases as a function of time to an extremum of -0.36~s$^{-1}$ around $t=8397$~s, when the tube crosses the $\tau_{\text R}=1$ layer. The negative sign here means that the flow is counter-clockwise looking in the positive $y$-direction. Within the tube, the main contribution to the vorticity is from the imbalance between $T_0$ and $T_1$, that is, from $T_0 + T_1$.
After the tube crossing the $\tau_{\text R}=1$ layer, the magnetic tension term $T_{4,y}$ starts becoming important and it acts opposite to the $T_0 + T_1$ term. This effectively reduces the mean $\omega_y$ within the tube as the tube rises into the upper layer as seen in the top panel of Fig~\ref{fig:omega_T_as_time}. 

\subsection{Force balance}\label{ss:force_balance}
\begin{figure}
	\centering
	\includegraphics[width=1\textwidth]{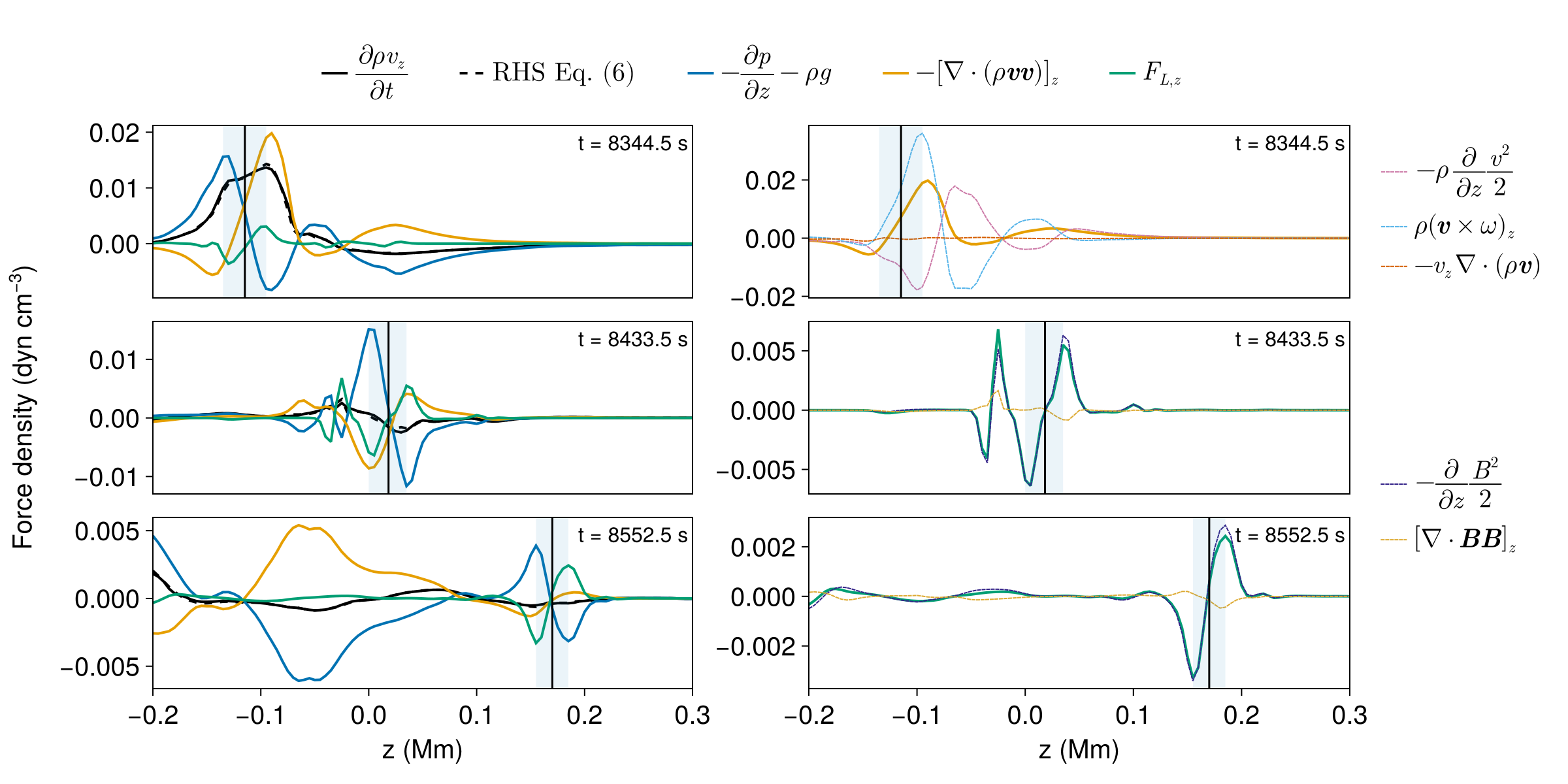}
	\caption{Force balance along the $z$ direction at $t=8344.5$, $8433.5$, and $8522.5$~s. Left panels: The black solid curve denotes the rate of change of the vertical momentum (the LHS of Eq.~\ref{eq:force_budget}) and the black dashed curve represents the sum on the RHS. The blue curve is the deviation from hydrostatic force balance ($-\frac{\partial p}{\partial z} - \rho g$), the orange curve is the divergence of the momentum advection ($-(\nabla\cdot\rho\mathbf{v}\mathbf{v})_z$), and the green curve represents the contribution of the Lorentz force. Right panels: The individual contributions to the divergence of momentum advection term at $t=8344.5$~s (right-top) and to the Lorentz force term at $t=8433.5$ and  $t=8552.5$~s (right middle and bottom). In each panel, the $z$ location of the centroid is marked by a vertical black solid line and the highlighted vertical strip in blue represents the flux-tube extent as defined by the flux-tube mask.}
	\label{fig:force_analysis_3times}
\end{figure}

In order to understand what causes the flux tube to rise, we analyze the forces acting on it. As previously described, we are interested in the motion of the flux tube in the selected $x$-$z$ plane. Here, we further restrict ourselves to the $z$ coordinate direction alone. 
As the flux tube rises, it also drifts horizontally in the $x$-$z$ plane. To compute the forces acting in the $z$-direction, 
we follow the rising flux tube by picking the $x$ position at every time instance.
As noted earlier, all derivatives are computed from the full 3D simulation volume prior to extracting the profiles along the $z$ direction. 
Figure~\ref{fig:force_analysis_3times} shows the force balance, as described by Eq.~\ref{eq:force_budget}, along the $z$ direction through the centroid of the flux tube at three different times. Here, the time-derivative is computed from two consecutive snapshots separated by 1~s and the individual contributions to the momentum equation are estimated as an average between the two snapshots.
The rate of change of vertical momentum (the LHS of Eq.~\ref{eq:force_budget}) is shown in black and the dashed curve represent the sum of all the contributions from its source terms (the RHS of Eq.~\ref{eq:force_budget}). The $z$ location of the centroid is marked by the vertical black line and the highlighted vertical strip in blue represents the flux-tube extent as defined by the mask. Initially, at $t=8344.5$~s, the momentum advection term due to the granular upflow in this region dominates, balanced only by the deviation from the hydrostatic equilibrium $-\partial p/\partial z - \rho g$. Since gas and magnetic pressures of the flux tube must be in approximate equilibrium, the gas pressure profile along the vertical axis through the tube center shows a dip within the tube. As a result, the pressure gradient force is directed mainly towards the interior of the tube peaking near the periphery of the tube. This is reflected in the profile of $-\partial p/\partial z -\rho g$ with the top part being negative and the bottom part of the tube having a positive value peaking on either side at the periphery of the tube.
The relative density deficit, $(\rho_{\rm ref} - \rho)/\rho_{\rm ref}$, is  0.24 within the tube, with the resulting buoyancy force, $F_{\rm buoy}$, contributing only around $2\times10^{-3}$~dyn~cm$^{-3}$, much smaller than any of the contributing forces shown in Fig.~\ref{fig:force_analysis_3times}. This shows that the density deficit within the flux tube is not sufficiently strong for it to buoyantly rise by itself. Thus, the flux tube is mainly carried by the vortex flow. 
The right panel for this time, $t=8344.5$~s, shows the contributions to the divergence of the momentum flux, which within the flux tube mainly arises from the fluid rotation part, $\rho (\mathbf{v}\times\boldsymbol{\omega})_z \approx \rho v_x\omega_y$, provided by the vortex flow within which the flux tube is embedded. 
The contribution to the advection term comes mainly from the strong $-x$ directed flow at the upper periphery of the tube. This can be seen in Fig 3b, first snapshot, where the arrows right above the flux tube are directed towards the left showing a strong $v_x$ component of $-7$ km/s. The $y$ component of vorticity ($\omega_y$) on the other hand reaches a strong negative value in the center of the tube, indicating counterclockwise rotation, and weakens towards the periphery of the tube. This results in a strong positive $\rho v_x\omega_y$, i.e. an upward force, peaking close to the upper periphery of the tube.
As the flux tube emerges above the $\tau_{\text R}=1$ layer, the momentum advection term and the Lorentz force term together compensate the hydrostatic imbalance. The main contribution to the Lorentz force comes from the magnetic pressure gradient term as shown in the right panel for $t=8433.5$~s. At $t=8552.5$~s the hydrostatic term is solely balanced by the magnetic pressure gradient part of the Lorentz force term. 
In this later stage of the flux tube evolution, magnetic tension quenches the vorticity within the flux tube as already mentioned in Sect.~\ref{ss:vorticity} and the magnetic pressure gradient balances the deviation from hydrostatic equilibrium
as suggested from the bottom two rows of Figure~\ref{fig:force_analysis_3times}.

\subsection{Three-dimensional structure of the emerging loop}\label{ss:3d_structure}
\begin{figure*}[ht!]
    \centering
    \includegraphics[width=1.\textwidth]{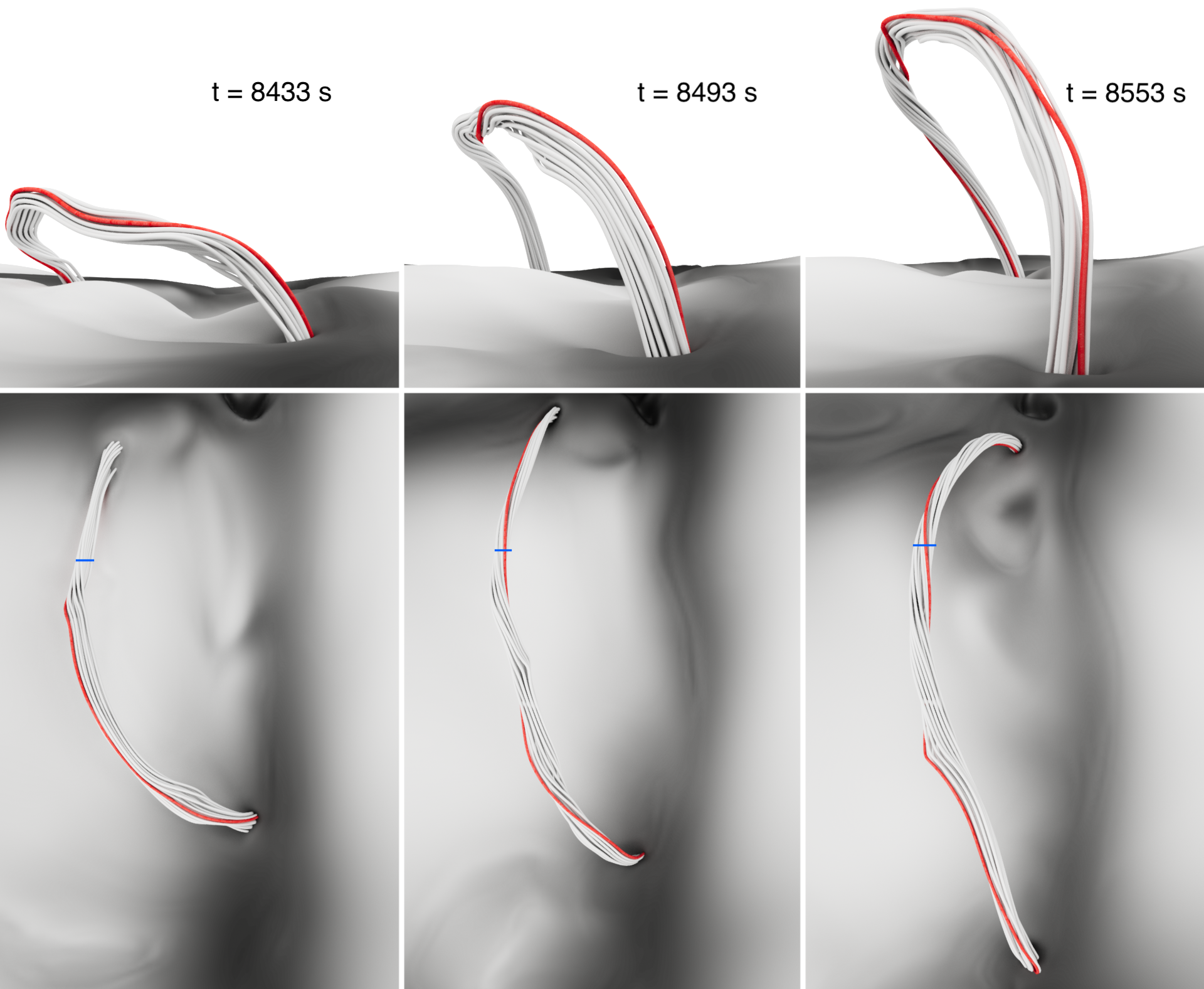}
    \caption{3D visualization of the emerging magnetic loop. The panels display the snapshots at $t=8433$, $8493$, and $8553$~s. The top panels show the side view along $+y$ direction and the bottom panels show a top-down view along $-z$ direction. The corrugated surface shows the $\tau_{\text R}=1$ layer colored by the temperature with darker regions showing cooler plasma. The magnetic field lines that form the loop are represented as small tubes. One representative field line is shown in red for each time to show how the field lines twist. The blue line in the bottom panels shows the position where the flux tube crosses the selected $x$-$z$ plane at $y=5.6525$~Mm.}
    \label{fig:3d_visualization}
\end{figure*}

We now look at the actual three-dimensional structure of the emerging loop. The initial flux bundle lying in the intergranular lane is advected by the vortical flow of the horizontally aligned vortex tube and as a consequence emerges as a tiny loop above the edge of the granule. Figure~\ref{fig:3d_visualization} shows the magnetic flux tube just after it rises above the $\tau_{\text R}=1$ surface at three selected times, $t=8433$, $8493$, and $8553$~s. The top panels show a view along the positive $y$ axis, while the bottom panels show the top down view. 
The location where the $x$-$z$ slice crosses the flux tube is marked by the blue line in the bottom panels.
The 3D view shows how the footpoints on either side of the loop are anchored in the intergranular lane. Even in the early stages before its emergence, the foot points are located around the same region. After the loop emerges above the $\tau_{\text R} =1$ surface, one of the footpoints (the lower one visible in the top-down view) gets dragged by the flow along the intergranular lane. 
Around $t=8450$~s, the two footpoints visible as opposite polarity patches on the $\tau_{\text R}=1$ surface are separated by approximately 580 km. The footpoints drift apart, with mainly the lower one moving further away along the $-x$ direction and at $t=8553$~s the separation between the two opposite polarity patches is about 725 km. The area of both foot point patches decreases during this time with the average diameter changing from 60~km to around 30~km, while the average $|B_z|$ in both locations remains in the range of 200  to 450 G.
The movement of the footpoint, along with the twist caused by the difference in flow on either end of the footpoint, increases the magnetic tension in the tube, which in turn results in suppressing the vorticity within the tube as described in Section~\ref{ss:vorticity} with reference to Figure~\ref{fig:omega_T_as_time}. However, the vortex flow at the edge of the granule remains uninfluenced by this and is still present and strong even at time $t=8553$~s.
The entire sequence looks like the magnetic flux tube is being swung by the underlying vortex flow like a one-half turn of a skipping rope with its end firmly held in the intergranular region.

\section{Discussion}\label{s:discussion} 
In this paper, we report on a detailed study of a single event of magnetic flux emergence in a high-resolution CO5BOLD simulation with a grid spacing of 5~km. We follow the evolution of a horizontal flux bundle present close below the optical surface $\tau_{\text R}= 1$ in a newly formed intergranular lane. At the edge of the fragmented granule, a pair of horizontal vortex tubes are generated due to the hydrodynamic baroclinic effect. The horizontal magnetic flux bundle is trapped in the eye of one of the vortices, which is then advected with the flow of the stronger vortex. In contrast to the typical picture of horizontal magnetic flux bundles rising due to buoyancy, the evolution of this flux tube is governed by the vortical flow field at the edge of the fragmented granule. During this evolution, the vorticity within the flux bundle is dictated mainly by the combination of compression/expansion and stretching/tilting until it emerges above the surface. The tube experiences a drag while ascending at a constant speed of approximately 1.44~km/s persisting for about 200~s. 
During its rise the magnetic field strength increases within the tube. Consequently, the magnetic tension term ($T_4$ of Eq.~\ref{eq:vorticity}) takes over acting opposite to the stretching/tilting term $T_1$, which quenches the vorticity within the magnetic flux tube. In the final stage when the magnetic flux tube has emerged into the atmosphere, 
the combination of momentum flux divergence and magnetic pressure gradient compensates for the remaining hydrostatic imbalance. Finally, the rise of the flux tube stalls when essentially magnetohydrostatic balance is reached.

The 3D view gives a more detailed and clearer picture of the emerging loop. The loop's origin can be traced back to the magnetic flux bundle that is present in a newly formed intergranular lane. We see that the tube has its footpoints anchored in the intergranular lane from where it initially originated.  Although it is unclear how the initial field appears in the intergranular lane, or if the magnetic field has any role to play in the formation of the new lane, the subsequent evolution of the flux bundle is dictated by the newly formed vortex flow at the edge of the fragmented granule. 
This evolution, starting with a flux bundle present in the newly formed intergranular lane (at $t\approx8190$~s) to getting it advected by the vortex flow near the edge of the granule, and further to its emergence ($t\approx8400$~s) as a tiny magnetic loop above the granule ($t\approx8550$~s), lasts for about 6 minutes. The typical timescales of small-scale emergence events reported from observations are around 10~minutes, of the order of the granular lifetimes. Here we see an emergence event that occurs on shorter timescales and at sub-granular spatial scales. We also note that the present event of flux emergence is a relatively shallow phenomenon, occurring very close to the surface within a depth of around 100~km.

To study this type of magnetic flux emergence in observations, we require a combination of high spatial resolution ($<0.1''$), high magnetic sensitivity on that spatial scale to both the line-of-sight and transversal field ($\sim$100~G), and a cadence well below the timescales of granular evolution ($<$30~s).
These observational constraints are necessary to infer the magnitude and orientation of the fields in the newly forming intergranular lane and their subsequent emergence as tiny loops within the fragmented granule. To follow the evolution right from below $\tau_{\text R}=1$, polarimetric observation in a wavelength range close to the local minimum of continuum opacity near 410~nm would be helpful. The opposite polarity footpoints cover an area with a diameter of 30 to 60~km near the surface ($\tau_{\text R}=1$ layer) and persist for over 100~s. This is marginally within the observational limit of DKIST (ViSP/VTF), both in terms of spatial resolution and integration times required to obtain an appreciable Stokes-$V$ signal to measure the changes in the line-of-sight component of the magnetic field at disk center. Detecting the time-varying linear polarization signal associated with the emerging loop-like structure that connects the two foot points is more challenging and depends on the spectral lines sampled.

The main limitation of this study is that we analyse a single event. Although, we identify a number of intergranular lanes hosting horizontal, lane-aligned magnetic fields in the simulation, it is unclear whether the event described here is typical of newly forming intergranular lanes in general. The conditions that determine whether the original lane-aligned field reemerges as a tiny loop or is completely shredded by the plasma flow remains to be investigated. Also the connection of this process to the small-scale dynamo (SSD) calls for further investigations. While we do not think that the process is a direct part of the SSD action, the original lane aligned magnetic field is most likely generated by the SSD, which then becomes recycled by the flux emergence process described here.

We expect the mechanism described here to commonly occur in high-resolution simulations of solar magnetoconvection provided that such coherent magnetic structures are sufficiently well resolved. The average width of the magnetic flux tube that we studied here is around 40 km, which means that a numerical resolution of even 10~km resolves it with  only 4 resolution elements across the tube. Therefore, simulations with coarser resolution may not be able to fully capture or start this process. We expect higher-resolution simulations to reveal such coherent structures and the mechanism presented in this paper to more commonly occur. Identifying and accounting for such processes that occur near the surface will improve our understanding of how magnetic flux gets recycled within the shallow surface layers. Future studies will also focus on the synthesis and analysis of spectra from this simulation to identify the spectral lines best suited for investigating these events and to determine the expected spectro-polarimetric signatures from them.

\section*{Conflict of Interest Statement}
The authors declare that the research was conducted in the absence of any commercial or financial relationships that could be construed as a potential conflict of interest.

\section*{Author Contributions}
GV: Conceptualization, Data curation, Formal analysis, Funding acquisition, Investigation, Methodology, Project administration,
Resources, Software, Validation, Visualization, Writing – original draft.
FR: Data curation, Investigation, Methodology, Resources, Software, Validation, Writing – review \& editing.
OS: Investigation, Methodology, Resources, Validation, Writing – review \& editing.

\section*{Funding}
Details of all funding sources should be provided, including grant numbers if applicable. Please ensure to add all necessary funding information, as after publication this is no longer possible.

\section*{Acknowledgments}
The simulations were run on Piz Daint at the Swiss National Supercomputing Centre, Switzerland, financed through the ACCESS programme of the SOLARNET project, which has received funding from the European Union Horizon 2020 research and innovation programme under grant agreement no 824135.

\section*{Data Availability Statement}
The data supporting the findings of this study are available from the corresponding author upon reasonable request.

\bibliographystyle{Frontiers-Harvard} 
\bibliography{vigeesh_ref}

\end{document}